\pdfoutput=1
\documentclass[11pt]{article}
\usepackage[margin=0.84in]{geometry}
\usepackage{booktabs}
\usepackage{graphicx}
\usepackage{hyperref}
\usepackage{amsmath}
\usepackage{amssymb}
\usepackage{xcolor}
\usepackage{microtype}
\usepackage{caption}

\hypersetup{
    colorlinks=true,
    linkcolor=blue!55!black,
    citecolor=blue!55!black,
    urlcolor=blue!55!black
}
\definecolor{boxbg}{HTML}{F8FAFC}
\definecolor{boxborder}{HTML}{CBD5E1}

\title{\textbf{The Weather Alibi: Cross-Carrier Causal Auditing of Airline ``Weather'' and Unmatched ``ATC/NAS'' Attribution in U.S.\ Federal Aviation Filings}}
\author{Joseph Call\\ \href{https://jbcallv.com}{\texttt{jbcallv.com}} \;$\cdot$\; \href{https://github.com/jbcallv/skyalibi}{\texttt{github.com/jbcallv/skyalibi}}}
\date{December 2026}

\begin{document}
\maketitle

\begin{abstract}
Under U.S.\ Department of Transportation (DOT) rules, airlines owe meal vouchers, hotels, and rebooking for controllable \emph{Air Carrier} disruptions, yet avoid liability when citing \emph{Extreme Weather} or the \emph{National Aviation System (NAS)}. We audit 26,354,274 U.S.\ domestic flights across the 60 busiest airports (2019 and May 2021--December 2025), aligned in UTC with NOAA ASOS sensors, 343,164 Convective SIGMETs, 68,808 FAA ground-stop/GDP advisories, and FAA aircraft registrations. Stripping late-inbound cascades leaves 21.04 million flights across four physical weather tiers; comparing rivals inside identical $(\text{Date}\times\text{Origin}\times\text{Dest}\times\text{2h UTC}\times\text{Aircraft Class})$ cells via CMH matching and Absorbed HDFE panels yields four findings. First, 74.2\% of mild-weather claims occur while every rival flies cleanly (67.6\% with $\ge 2$ rivals; 71.3\% with $\ge 3$, vs.\ 35.1\% in severe storms). Second, mild-weather attribution spikes at Allegiant ($+7.83/1\text{k}$), Frontier ($+4.05/1\text{k}$), Spirit ($+3.08/1\text{k}$), and American ($+1.18/1\text{k}$; $+1.63/1\text{k}$ first-wave), while mild-weather leaders show zero excess in real storms. Third, \emph{Pure Unmatched ATC/NAS} (zero FAA hold) is 8--10$\times$ larger (109,630 flights in 2025; $\approx 1.24\text{M}$ excess pax/yr), including a gate-delayed channel ($\approx 501\text{k}$ pax/yr) led by Allegiant, Spirit, and Alaska; at LAX, SkyWest's Delta-branded clear-sky weather claims fell 95.5\% after Terminal 3 opened. Fourth, after DOT's September 2022 dashboard, eight of ten carriers shifted 3h+ disruptions from Air Carrier into Weather. All headline findings pass 500-rep permutation falsification (4.80\% Type-I error).
\end{abstract}

\section{Introduction}
When a U.S.\ domestic flight is delayed three hours or canceled, a single airline-reported cause code determines whether stranded passengers receive meal vouchers, overnight hotel rooms, and rebooking assistance---or nothing. Under federal reporting rules, airlines self-classify disruptions into controllable \emph{Air Carrier} causes versus non-controllable \emph{Extreme Weather} and \emph{National Aviation System (NAS)} causes. This self-reporting structure creates an asymmetric financial incentive: attributing an ambiguous disruption to weather or air traffic control shields the carrier from enforceable consumer-care obligations and protects public on-time rankings.

Despite repeated regulatory concern, no public flight-level causal audit has measured whether competing airlines facing identical physical weather, flight corridors, and air traffic control conditions attribute disruptions to weather or NAS at systematically different rates. We bridge this gap by assembling a unified five-source panel of 26.35 million U.S.\ domestic flights across six calendar years (2019 and May 2021--December 2025) and auditing all ten major reporting carriers head-to-head inside exact spatiotemporal and equipment-class strata.

\medskip
\noindent\fcolorbox{boxborder}{boxbg}{%
\begin{minipage}{\dimexpr\textwidth-2\fboxsep-2\fboxrule\relax}
\small
\textbf{Summary of Core Findings}
\begin{enumerate}
    \setlength{\itemsep}{3pt}\setlength{\topsep}{3pt}
    \item \textbf{Mild weather serves as plausible cover:} In warm mild flyable weather (zero severe METAR, zero FAA ground stops or delay programs), 74.2\% of weather-coded disruptions occur while every matched rival flies cleanly---holding at 67.6\% ($\ge 2$ rivals) and 71.3\% ($\ge 3$ rivals), versus 35.1\% during real storms. Excess attribution spikes at Allegiant, Frontier, Spirit, and American, while United, Delta, Alaska, JetBlue, and Southwest attribute significantly less.
    \item \textbf{The 110k/yr Unmatched ATC/NAS loophole is 8--10$\times$ larger:} Pure Unmatched NAS claims (zero FAA hold, excluding Extreme Weather) total 100,976 flyable flights/year (109,630 in 2025; $\approx 1.24\text{M}$ excess passengers/year). Separating gate-delayed flights ($\text{DepDelay}\ge 15\text{m}$) from on-time-departure block overruns isolates an indisputable gate-level NAS excess ($\approx 501\text{k}$ pax/yr) led by Allegiant, Spirit (82-minute average gate hold), and Alaska ($2.37\times$ rivals).
    \item \textbf{Brand-specific coding holds aircraft, crews, and weather constant:} At LAX under spotless clear skies, identical regional operator SkyWest (\texttt{OO}) coded 45.55/1k flights as weather delays for Delta in 2021--2022 versus 0--1.64/1k for United, American, and Alaska, before collapsing 95.5\% to 2.07/1k immediately after Delta opened LAX Terminal 3 in mid-2022.
    \item \textbf{Payout-threshold substitution after September 2022:} Following DOT's enforceable 3-hour+ consumer-care dashboard, eight of ten carriers shifted payout-eligible 3-hour+ warm-flyable disruptions from Air Carrier into Weather (led by Spirit $+21.1\text{ pp}$ and Frontier $+9.1\text{ pp}$), while short non-payout delays (15--179 min) fell ($1.08\% \to 0.89\%$).
\end{enumerate}
\end{minipage}%
}
\medskip

\section{Institutional Background and Related Work}
Under 14 CFR Part 234, large U.S.\ marketing carriers report flight-level arrival delays ($\ge 15$ minutes) and cancellations to the Bureau of Transportation Statistics (BTS) across five cause categories: \emph{Air Carrier} (maintenance, crew, fueling, cleaning, scheduling), \emph{Extreme Weather} (actual or forecasted severe meteorological conditions), \emph{NAS} (non-extreme weather, airport operations, heavy traffic volume, air traffic control), \emph{Late-Arriving Aircraft}, and \emph{Security}.

Consumer-care obligations hinge directly on these self-assigned labels. On September 2, 2022, DOT launched its Airline Customer Service Dashboard, rendering carrier commitments legally enforceable under 49 U.S.C.\ \S 41712---including meal vouchers for controllable delays $\ge 3$ hours across all ten major carriers and overnight hotel accommodations across nine of ten carriers (all except Frontier). In October 2024, DOT further codified automatic cash refund rules for canceled or significantly delayed flights. Yet as the U.S.\ Government Accountability Office documented in Report GAO-23-105524~\cite{gao2023}, enforcement of passenger protections remains constrained by uneven reporting transparency and limited federal auditing of airline-declared disruption causes. In October 2024, DOT Office of Inspector General Audit AV2025003~\cite{oig2024} underscored this vulnerability directly, finding that BTS lacks formal procedures to verify carrier-reported delay causes and that over 50\% of carrier-reported NAS delays fail to match FAA air-traffic records.

Empirical aviation economics has long studied strategic airline behavior around federal performance metrics. Mayer and Sinai~\cite{mayer2003} showed how hub concentration internalizes network congestion externalities, creating structural differences in baseline delay exposure across hubs that naive carrier comparisons conflate with operational fault. Rupp and Holmes~\cite{rupp2006} demonstrated that carriers selectively cancel lower-revenue flights when capacity tightens. Focusing directly on BTS disclosures, Forbes, Lederman, and Tombe~\cite{forbes2015} documented sharp arrival-timestamp bunching immediately below the 15-minute delay threshold when airlines transitioned from manual to automated ACARS timekeeping, and Forbes, Lederman, and Yuan~\cite{forbes2019} analyzed strategic ex-ante schedule padding. None of these studies, however, perform a cross-carrier causal audit of \emph{cause-code attribution} itself using matched meteorological, en-route radar, FAA flow-control, and aircraft-capability controls.

\section{Data Integration and Causal Identification}
We merge five public datasets across the 60 busiest U.S.\ airports covering January--December 2019 and May 2021--December 2025 (68 months; excluding pandemic schedule collapses in March 2020--April 2021 and two documented blank-archive FAA dates, August 24--25, 2025):
\begin{enumerate}
    \item \textbf{BTS Marketing Carrier On-Time Performance:} 26,354,274 scheduled flights exposing both \texttt{Marketing\_Airline\_Network} and regional \texttt{Operating\_Airline}, converted to exact UTC via IANA airport timezones and \texttt{CRSElapsedTime}.
    \item \textbf{NOAA / IEM ASOS \& METAR:} 360 airport-year hourly and SPECI archives recording visibility, cloud ceilings, winds, gusts, precipitation, freezing/frost temperatures, and weather hazard codes.
    \item \textbf{AWC Convective SIGMET Polygons:} 343,164 historical storm polygons intersected against 50 nm (and 100 nm sensitivity) buffered great-circle routes across every spanned flight hour.
    \item \textbf{FAA ATCSCC Ground Stop \& GDP Archive (v1.0.1):} 68,808 airport flow advisories~\cite{zenodo2026}, buffered $-120\text{m}/+60\text{m}$ around each flight to absorb post-GDP recovery queues.
    \item \textbf{FAA Civil Aircraft Registry:} 320,225 registrations joined on \texttt{Tail\_Number} to stratify flights into \texttt{mainline\_narrowbody}, \texttt{mainline\_widebody}, \texttt{regional\_jet}, and \texttt{turboprop}.
\end{enumerate}

\subsection{Preempting Twelve Operational Confounders}
Before filtering to Top-60 airports, every physical aircraft (\texttt{Tail\_Number}) is chained chronologically across \emph{all} U.S.\ flights to strip late-inbound aircraft cascades ($\text{PrevArrDelay} \ge 15\text{m}$ or prior weather delay), yielding 21.04 million non-propagated flights. Rather than discarding everyday weather (which removes 80\% of flights), we partition all 21.04M flights strictly by exogenous meteorological and FAA indicators into four mutually exclusive physical regimes:
\begin{itemize}
    \item \textbf{Tier 0 (Spotless Clear, 5.41M flights):} Origin and destination VFR ($\text{visibility} \ge 5$ SM, ceiling $\ge 3{,}000$ ft, wind $<20$ kt, gust $<28$ kt, precip $<0.05$ in, zero hazards), above freezing ($\text{temp} > 36^\circ\text{F}$ to exclude legitimate wing de-icing), zero severe weather within $\pm 6$ hours (forecast-exoneration buffer), zero 50 nm SIGMET, zero FAA TMI.
    \item \textbf{Tier 1 (Mild Flyable Weather, 11.58M flights):} Zero severe METAR and zero FAA Ground Stop/GDP, split into \textbf{Tier 1a Warm Mild Weather} (10.11M flights, above freezing---the core ``Weather Alibi'' regime where overcast skies, light rain, breezes, or distant convection occur while aircraft routinely operate) and \textbf{Tier 1b Freezing Mild Weather} (1.47M flights).
    \item \textbf{Tier 2 (Moderate Weather / Active FAA GDP, 0.80M flights):} Non-severe METAR with active FAA flow control, additionally tested inside shared multi-carrier hubs to isolate hub slot compression.
    \item \textbf{Tier 3 (Severe Storm / FAA Weather Ground Stop, 3.25M flights):} Severe airport METAR (LIFR, gusts $\ge 40$ kt, thunderstorms/snow/icing) or active FAA Weather Ground Stop.
\end{itemize}

\begin{figure}[t]
\centering
\includegraphics[width=\textwidth]{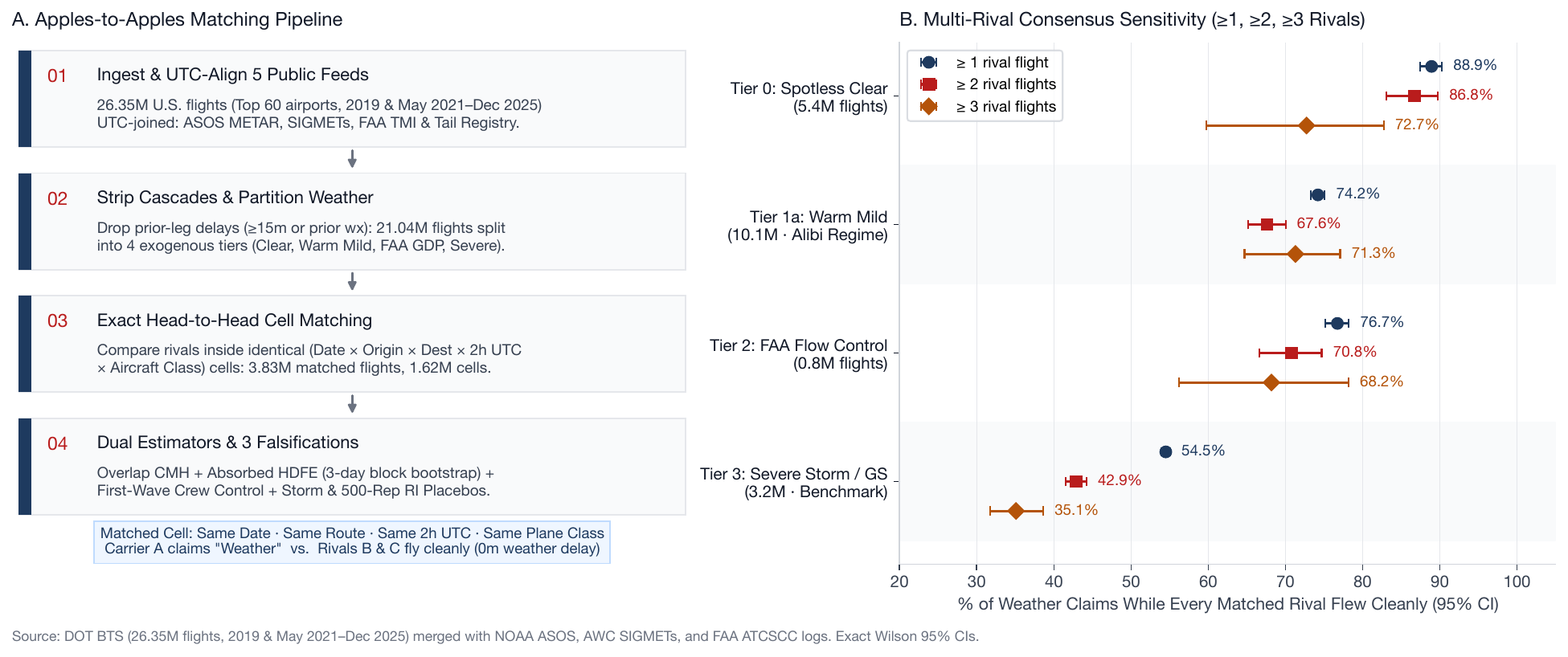}
\caption{Apples-to-apples cross-carrier matching pipeline (A) and rival-count sensitivity verifying that roughly 7 in 10 mild-weather claims occur while every matched rival flies cleanly even when requiring $\ge 2$ or $\ge 3$ competing flights in the exact same cell (B).}
\label{fig:pipeline}
\end{figure}

\subsection{Outcome Definitions, Estimators, and Cluster-Robust Inference}
Our primary dominant-cause weather indicator is
\begin{align*}
Y_i^{\text{wx,any}} = \mathbf{1}\bigl[&(\neg\text{Cancelled}_i \land \text{WeatherDelay}_i\ge 15 \land \text{WeatherDelay}_i\ge \text{CarrierDelay}_i) \\
&\lor (\text{Cancelled}_i \land \text{Code}_i=\text{B})\bigr],
\end{align*}
preventing delay-versus-cancellation substitution and incidental minor-minute attribution. To isolate the second non-controllable loophole without double-counting, we define an orthogonal \textbf{Pure Unmatched NAS} indicator $Y_i^{\text{unas}} = \mathbf{1}[Y_i^{\text{wx+unas}} \land \neg Y_i^{\text{wx,any}}]$ capturing dominant NAS disruptions with zero FAA GS/GDP, and decompose it into \textbf{Gate-Delayed Unmatched NAS} ($\text{DepDelay}\ge 15\text{m}$) versus \textbf{On-Time-Departure Block Overruns} ($\text{DepDelay}<15\text{m}$).

Inside competitive multi-carrier strata $s=(o,d,\tau,e)$ matching exact date, directed route, 2-hour UTC departure block, and aircraft class, we pair two co-primary estimators:
\begin{enumerate}
    \item \textbf{Overlap-Weighted (CMH) Exact-Stratum Matching:} $\hat{\tau}_c = \sum_s w_{c,s}(\bar{Y}_{c,s}-\bar{Y}_{-c,s})/\sum_s w_{c,s}$ with variance-optimal overlap weights $w_{c,s}=n_{c,s}n_{-c,s}/(n_{c,s}+n_{-c,s})$ and 3-day contiguous block cluster bootstrap ($B=1{,}000$, Benjamini--Hochberg FDR) absorbing multi-day national storm correlation.
    \item \textbf{Network-Consistent Absorbed HDFE Panel Model:} $Y_i = \alpha_{s(i)} + \sum_c \beta_c\mathbf{1}[C_i=c] + \gamma^\top Z_i + \varepsilon_i$, absorbing exact stratum fixed effects while controlling continuous residual visibility, wind, temperature, scheduled block time, and prior-leg delay ($Z_i$), using conservative maximum of Date-level and Two-Way Origin/Dest-Date cluster-robust standard errors~\cite{cgm2011} alongside fixed-effects PPML rate-ratio cross-checks.
\end{enumerate}
To bound unobservable cross-tail crew cascades (BTS omits crew IDs), we separately estimate \textbf{First-Wave Morning Departures} (05:00--08:30 local, overnight-parked aircraft with FAA Part 117 crew rest). To control for baseline mechanical-reliability differences, we estimate the \textbf{Conditional Disrupted Weather-Share Gap} among disrupted flights ($\text{ArrDelay}\ge 15$ or canceled).

\section{Empirical Findings}

\subsection{Multi-Rival Consensus and the Mild-Weather Alibi Gradient}
Across 2.18 million matched warm mild-weather flights (Tier 1a), \textbf{74.2\%} of weather-coded disruptions (6,782 of 9,140 events; 95\% CI: $[73.3\%, 75.1\%]$) occurred while \emph{every} competing airline on the identical route, 2-hour window, and aircraft class took off with zero weather delay or cancellation (88.9\% on spotless clear days; 76.7\% under FAA GDPs). Tightening the matching threshold to require multiple rival flights inside the exact cell confirms this is not a single-rival artifact (Figure~\ref{fig:pipeline}B): in warm mild weather, the all-rivals-clean rate stays at \textbf{67.6\%} ($n=1{,}405$) with $\ge 2$ rival flights, \textbf{71.3\%} ($n=202$) with $\ge 3$ rival flights, and \textbf{66.9\%} ($n=1{,}087$) with $\ge 2$ \emph{distinct} competing airlines. During genuine Tier 3 severe storms ($\ge 3$ rivals), the same metric plunges by half to \textbf{35.1\%}.

\begin{table}[t]
\centering
\caption{Matched Carrier Excess Attribution Across Weather Regimes (per 1,000 Flights; 3-Day Block Bootstrap 95\% CIs; FDR: $^{*}q<0.05$, $^{**}q<0.01$, $^{***}q<0.001$)}
\label{tab:main}
\renewcommand{\arraystretch}{1.15}
\resizebox{\textwidth}{!}{%
\begin{tabular}{lrrrrr}
\toprule
Carrier & Tier 0 Clear & Tier 1a Mild Warm & First-Wave Warm & Pure Unmatched NAS & Severe Placebo (\%) \\
\midrule
Allegiant (G4) & $+1.87\;[-0.63, +4.74]$ & $\mathbf{+7.83}^{**}\;[+2.80, +13.16]$ & $-2.08\;[-9.84, +4.33]$ & $\mathbf{+38.87}^{***}\;[+26.63, +50.66]$ & $n<100$ \\
Frontier (F9) & $\mathbf{+2.37}^{***}\;[+1.28, +3.84]$ & $\mathbf{+4.05}^{***}\;[+2.82, +5.35]$ & $+0.03\;[-0.80, +0.90]$ & $\mathbf{+22.30}^{***}\;[+20.37, +24.31]$ & $-8.6\;[-29.4, +9.8]$ \\
Spirit (NK) & $\mathbf{+2.15}^{**}\;[+0.99, +3.68]$ & $\mathbf{+3.08}^{***}\;[+1.60, +4.76]$ & $\mathbf{+4.00}^{***}\;[+2.47, +5.84]$ & $\mathbf{+20.42}^{***}\;[+18.75, +22.14]$ & $+4.4\;[-17.4, +24.9]$ \\
American (AA) & $-0.05\;[-0.33, +0.26]$ & $\mathbf{+1.18}^{***}\;[+0.66, +1.77]$ & $\mathbf{+1.63}^{***}\;[+0.98, +2.30]$ & $\mathbf{-2.08}^{***}\;[-3.18, -1.11]$ & $+39.4^{***}\;[+21.3, +56.5]$ \\
Hawaiian (HA) & $\mathbf{+1.43}^{***}\;[+0.87, +2.10]$ & $\mathbf{+1.17}^{**}\;[+0.29, +2.02]$ & $\mathbf{+2.39}^{*}\;[+0.58, +4.41]$ & $\mathbf{-30.71}^{***}\;[-34.16, -27.39]$ & $n<100$ \\
Southwest (WN) & $\mathbf{-0.46}^{**}\;[-0.75, -0.18]$ & $\mathbf{-0.65}^{*}\;[-1.18, -0.11]$ & $\mathbf{-0.85}^{**}\;[-1.35, -0.37]$ & $\mathbf{-5.52}^{***}\;[-6.37, -4.69]$ & $+58.6^{*}\;[+11.1, +110.2]$ \\
JetBlue (B6) & $-0.30\;[-0.78, +0.19]$ & $\mathbf{-0.84}^{*}\;[-1.51, -0.16]$ & $-0.12\;[-0.97, +0.84]$ & $\mathbf{+7.14}^{***}\;[+5.34, +9.06]$ & $-31.7\;[-62.1, -5.2]$ \\
Alaska (AS) & $\mathbf{-1.02}^{***}\;[-1.42, -0.65]$ & $\mathbf{-0.84}^{***}\;[-1.22, -0.49]$ & $\mathbf{-0.67}^{*}\;[-1.28, -0.11]$ & $\mathbf{+31.14}^{***}\;[+29.49, +32.81]$ & $-38.8^{*}\;[-68.5, -8.3]$ \\
Delta (DL) & $+0.13\;[-0.22, +0.40]$ & $\mathbf{-1.15}^{***}\;[-1.55, -0.77]$ & $-0.49\;[-0.94, +0.02]$ & $\mathbf{-10.90}^{***}\;[-11.69, -10.01]$ & $-25.8^{**}\;[-41.5, -12.3]$ \\
United (UA) & $\mathbf{-1.04}^{***}\;[-1.36, -0.74]$ & $\mathbf{-1.21}^{***}\;[-1.80, -0.68]$ & $\mathbf{-1.81}^{***}\;[-2.35, -1.27]$ & $\mathbf{-6.84}^{***}\;[-7.85, -5.71]$ & $-16.5^{*}\;[-29.5, -3.0]$ \\
\bottomrule
\end{tabular}%
}
\end{table}

\begin{figure}[t]
\centering
\includegraphics[width=\textwidth]{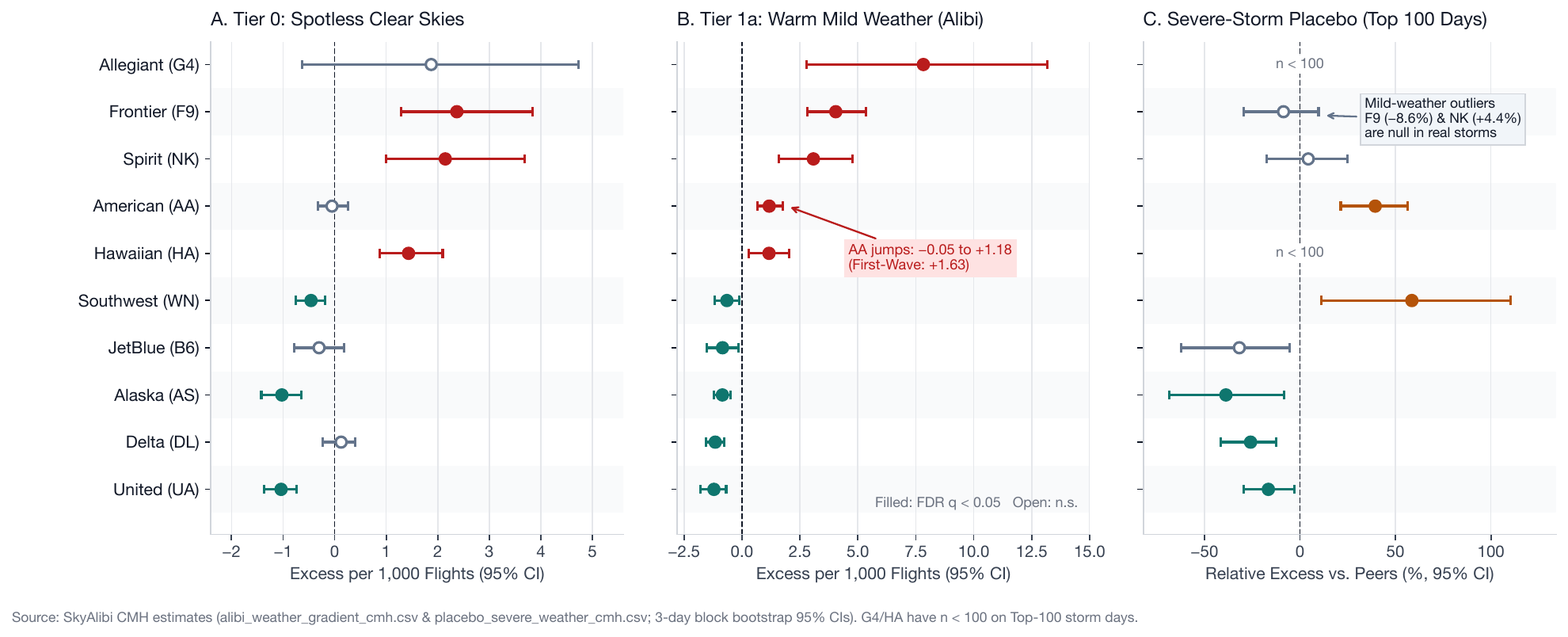}
\caption{Matched CMH excess weather attribution across Spotless Clear skies (A), Warm Mild Weather (B), and the Top-100 Severe-Storm Placebo (C). Mild-weather leaders Frontier ($-8.6\%$, $q=0.47$) and Spirit ($+4.4\%$, $q=0.76$) show zero excess during genuine severe storms.}
\label{fig:gradient}
\end{figure}

Table~\ref{tab:main} and Figure~\ref{fig:gradient} show how sharply carrier attribution diverges once mild flyable weather offers plausible cover. Ultra-low-cost carriers lead overall excess weather attribution: Allegiant ($+7.83/1\text{k}$), Frontier ($+4.05/1\text{k}$), and Spirit ($+3.08/1\text{k}$) replicate virtually identically in Absorbed HDFE panels ($+7.80$, $+4.06$, and $+2.99/1\text{k}$). Spirit exhibits the starkest direct substitution fingerprint, pairing excess warm mild-weather attribution with $-13.78/1\text{k}$ ($q<10^{-13}$) \emph{fewer} controllable Air Carrier disruptions. Frontier's excess concentrates overwhelmingly in advance unassigned-tail (\texttt{Tail\_Number = NULL}) \texttt{Code B} cancellations and surged after September 2022 from $-0.06/1\text{k}$ ($q=0.91$) to $+5.83/1\text{k}$ ($q<10^{-5}$) in 2022--2024 and $+3.37/1\text{k}$ in 2024--2025.

Among the Big Four legacy airlines, \textbf{American Airlines} displays a textbook mild-weather alibi. Completely neutral on spotless clear days ($-0.05/1\text{k}$, $q=0.74$), American jumps to $+1.18/1\text{k}$ in warm mild weather ($1.55\times$ Delta and $1.55\times$ United head-to-head), rises further to $+1.63/1\text{k}$ on overnight-rested first-wave departures ($1.85\times$ all rivals; $4.52\times$ United head-to-head), attributes $+1.36\text{ pp}$ more of its disrupted flights to weather, surges to $+6.35/1\text{k}$ under FAA GDPs ($+3.40/1\text{k}$ inside shared multi-carrier hubs), and posts a $3.30/1\text{k}$ lone weather-blamer rate (2,294 flights---58\% above Delta, United, and Southwest). In 2025 alone, American and its regional subsidiary PSA (\texttt{OH}) accounted for 7 of the top 10 warm mild-weather airport hotspots nationwide (e.g., IAH $22.2/1\text{k}$, $5.2\times$ airport average; BNA $21.0/1\text{k}$, $5.0\times$). Conversely, Delta, United, Alaska, JetBlue, and Southwest consistently blame weather less than matched competitors across flyable regimes.

\subsection{Within-Operator Natural Experiment: SkyWest at LAX}
\begin{figure}[t]
\centering
\includegraphics[width=\textwidth]{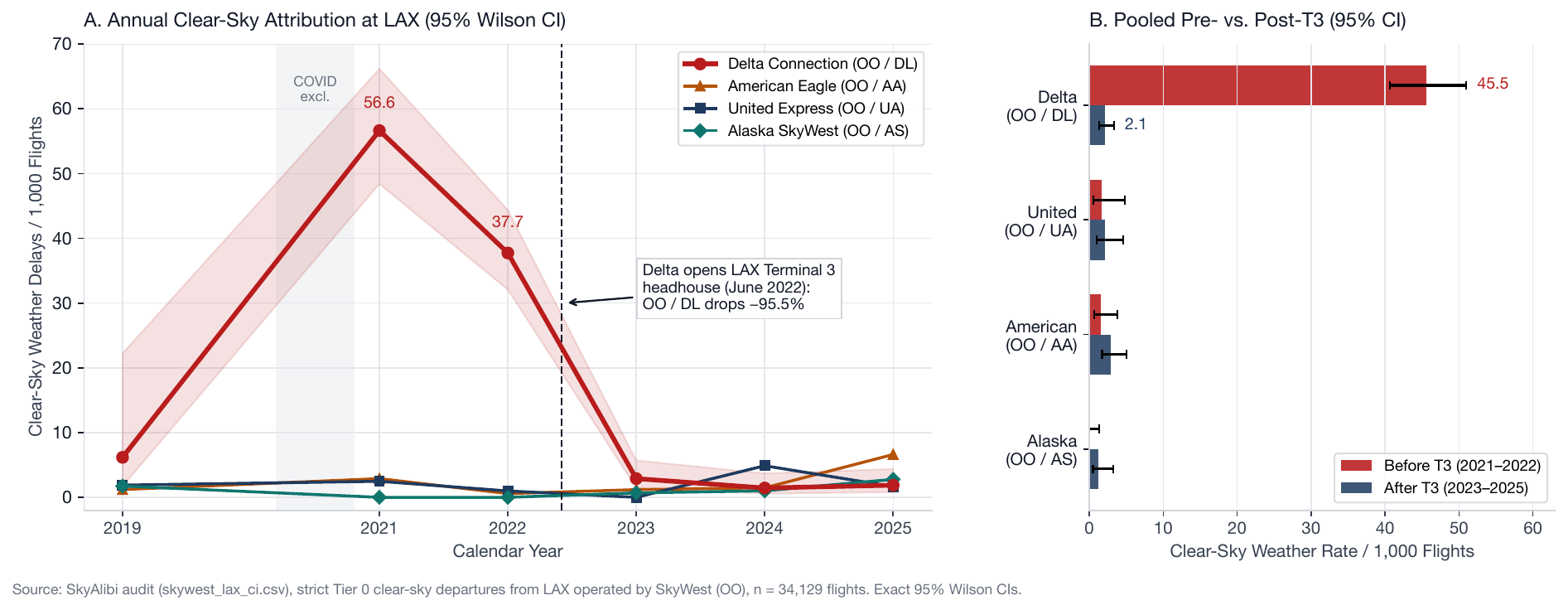}
\caption{Within-operator natural experiment at LAX: identical regional operator SkyWest (\texttt{OO}) coded 45.55/1k clear-sky weather delays under Delta's brand in 2021--2022 versus 0--1.64/1k for peers, then collapsed 95.5\% to 2.07/1k after Delta opened LAX Terminal 3.}
\label{fig:skywest}
\end{figure}

Auditing regional operator \textbf{SkyWest (\texttt{OO})} across its four mainline brands at Los Angeles International Airport (LAX) holds aircraft type, crews, runways, and meteorology strictly constant (Figure~\ref{fig:skywest}). Across 2021--2022 clear-sky LAX departures, SkyWest coded \textbf{45.55/1k} flights (95\% CI: $[40.68, 50.97]$; 288 of 6,323 flights---peaking at $56.64/1\text{k}$ in 2021 and $37.74/1\text{k}$ in 2022) as weather delays when flying under \textbf{Delta's brand}, versus $1.64/1\text{k}$ for United, $1.60/1\text{k}$ for American, and $0.00/1\text{k}$ for Alaska. Immediately after Delta opened its new LAX Terminal 3 headhouse in mid-2022, Delta-branded SkyWest weather attribution collapsed \textbf{95.5\%} across 2023--2025 to \textbf{2.07/1k} ($[1.29, 3.31]$; 17 of 8,212 flights), becoming statistically indistinguishable from United ($2.11/1\text{k}$), American ($2.95/1\text{k}$), and Alaska ($1.26/1\text{k}$). Because the physical operator, fleet, and skies never changed, this collapse demonstrates that gate-congestion or brand-specific coding policies---not weather---drove the 2021--2022 spike.

\subsection{The 110k/yr Unmatched ATC/NAS Loophole: Gate Delays vs.\ Block Overruns}
\begin{figure}[t]
\centering
\includegraphics[width=\textwidth]{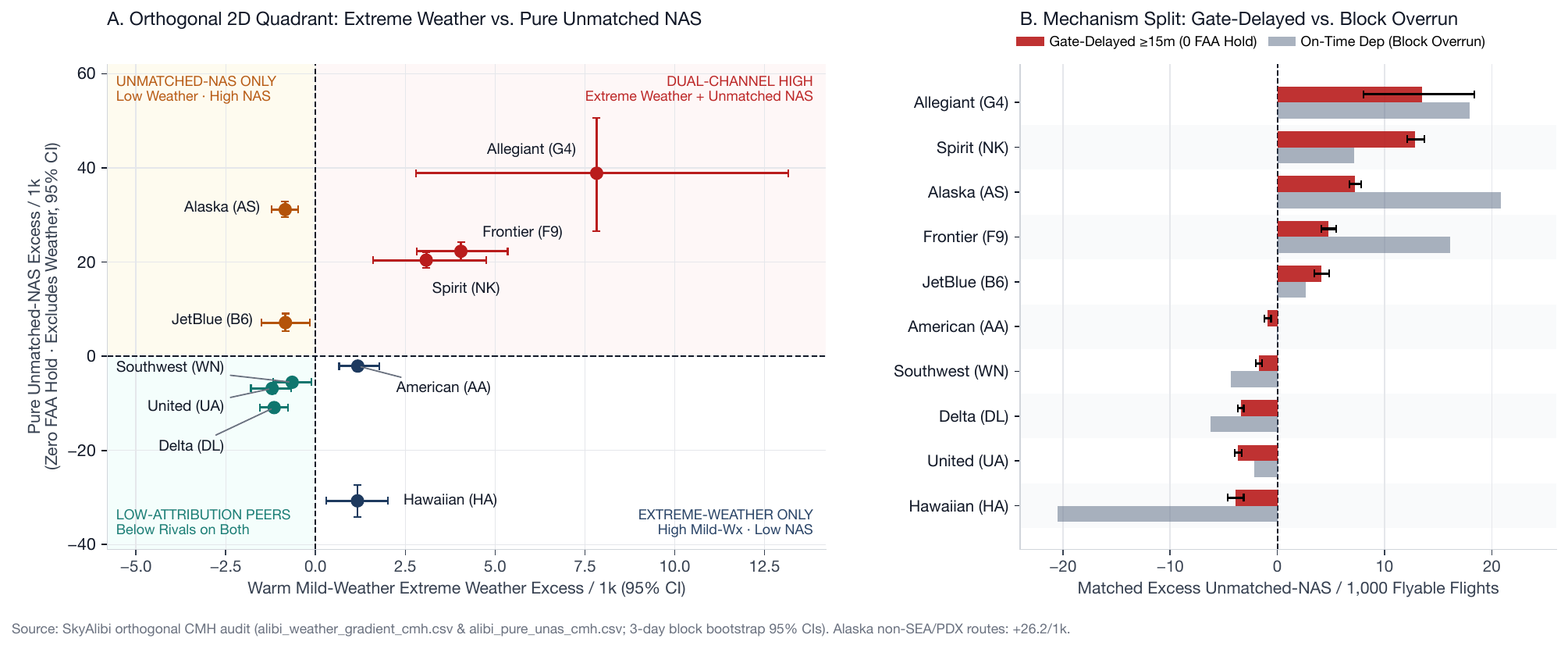}
\caption{Orthogonal 2D quadrant mapping warm mild-weather Extreme Weather excess against Pure Unmatched-NAS excess (A) and mechanism split isolating Gate-Delayed ($\text{DepDelay}\ge 15\text{m}$, zero FAA hold) from On-Time-Departure block overruns (B; 3-day block bootstrap 95\% CIs).}
\label{fig:quadrant}
\end{figure}

Across Top-60 airports in flyable weather with zero FAA ground stops or delay programs, raw \emph{Pure Unmatched NAS} claims average \textbf{100,976 flights/year} (\textbf{109,630 in 2025}; 142,098 across all non-propagated flights with $\text{NAS}\ge 15\text{m}$ and zero FAA TMI)---8--10$\times$ larger than Extreme Weather. Mapping orthogonal Pure Unmatched NAS against Extreme Weather reveals four distinct carrier channels (Figure~\ref{fig:quadrant}A): \textbf{Dual-Channel High} (Allegiant, Frontier, Spirit), \textbf{Unmatched-NAS Only} (Alaska $+31.14/1\text{k}$ NAS despite $-0.84/1\text{k}$ Extreme Weather; JetBlue $+7.14/1\text{k}$), \textbf{Extreme-Weather Only} (American and Hawaiian), and \textbf{Low-Attribution Peers} (Delta, United, Southwest).

Two obvious counterarguments---local Seattle/Portland TRACON metering and tighter scheduled block times---fail immediately in the data. Restricting strictly to non-SEA and non-PDX routes ($n=67{,}516$ matched Alaska flights), Alaska's matched unmatched-NAS excess remains $+26.22/1\text{k}$ (95\% CI: $[+23.81, +28.75]$). Meanwhile, Alaska schedules virtually identical block times to matched competitors ($-0.44$ min overall; $+0.76$ min \emph{longer} off SEA/PDX), and Frontier schedules $+5.78$ min longer. In 2025 warm mild weather, Alaska held 8 of the top 10 airport unmatched-NAS hotspots nationwide, including FLL ($152.3/1\text{k}$, $3.04\times$ rivals), TPA ($140.3/1\text{k}$, $2.96\times$), DCA ($136.6/1\text{k}$, $2.52\times$), and SMF ($131.2/1\text{k}$, $5.31\times$).

Crucially, decomposing Pure Unmatched NAS by departure status separates two distinct mechanisms (Figure~\ref{fig:quadrant}B and Table~\ref{tab:nas_policy}):
\begin{itemize}
    \item \textbf{Gate-Delayed Unmatched NAS ($\text{DepDelay}\ge 15\text{m}$, Zero FAA Hold):} Flights sit delayed at the departure gate for 49--86 minutes on average with zero FAA flow control while matched rivals depart cleanly, yet carriers attribute the delay to \texttt{NAS}. Allegiant ($+13.49/1\text{k}$), Spirit ($+12.86/1\text{k}$; 29.0\% of all gate-delayed flyable flights, averaging 82.2 minutes at the gate with only $+4.1$ minutes of en-route overrun), Alaska ($+7.22/1\text{k}$, $2.37\times$ matched rivals), Frontier ($+4.78/1\text{k}$), and JetBlue ($+4.13/1\text{k}$) all sit sharply above negative-excess peers (Delta, United, Southwest, American, Hawaiian). Severe $60\text{m}+$ unmatched NAS replicates the exact same five leaders.
    \item \textbf{On-Time-Departure Block Overruns ($\text{DepDelay}<15\text{m}, \text{ArrDelay}\ge 15\text{m}$):} Accounts for 74\% of Alaska's headline unmatched-NAS excess ($+20.85/1\text{k}$) and 77\% of Frontier's ($+16.08/1\text{k}$), because Alaska overruns scheduled block time twice as often as Delta ($54.9/1\text{k}$ vs.\ $26.1/1\text{k}$) and defaults 77.4\% of overruns into \texttt{NAS} (compared with Hawaiian's 4.3\%). Explicitly separating these two mechanisms prevents conflating mechanical block-overrun coding with true gate-level NAS excess.
\end{itemize}

\subsection{Post-September 2022 Payout-Threshold Shift and Conservative Scale}
\begin{figure}[t]
\centering
\includegraphics[width=\textwidth]{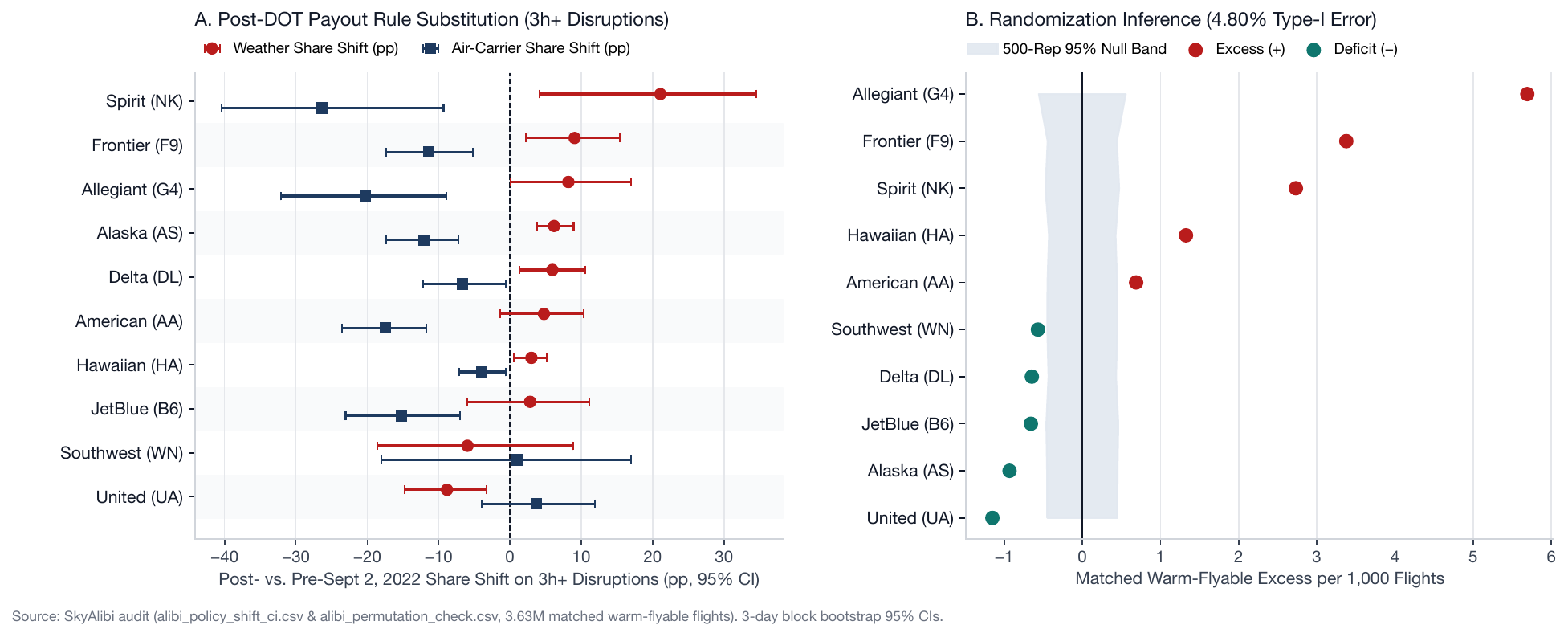}
\caption{Post-September 2022 payout-threshold attribution shifts on 3h+ warm-flyable disruptions with 3-day block bootstrap 95\% CIs (A) and 500-replicate cluster-preserving randomization inference confirming calibrated null behavior at 4.80\% empirical Type-I error (B).}
\label{fig:policy}
\end{figure}

Evaluating the exact \textbf{3-hour+ delay and cancellation threshold} where DOT's September 2, 2022 dashboard made meal vouchers and hotels legally enforceable reveals crisp threshold-specific substitution (Figure~\ref{fig:policy}A and Table~\ref{tab:nas_policy}). On short non-payout delays (15--179 minutes), industry-wide weather share fell after September 2022 ($1.08\% \to 0.89\%$). On payout-eligible 3-hour+ warm-flyable disruptions, \textbf{eight of ten carriers} increased their Weather share while reducing their Air Carrier share---led by Spirit ($+21.1\text{ pp}$ weather / $-26.4\text{ pp}$ carrier), Frontier ($+9.1\text{ pp}$ / $-11.4\text{ pp}$), Allegiant ($+8.2\text{ pp}$ / $-20.3\text{ pp}$), Alaska ($+6.2\text{ pp}$), Delta ($+5.9\text{ pp}$), and American ($+4.8\text{ pp}$ weather / $-17.4\text{ pp}$ carrier; matched warm-flyable excess tripling post-October 2024 to $+1.47/1\text{k}$). Only United ($-8.8\text{ pp}$ weather / $+3.7\text{ pp}$ carrier) and Southwest ($-6.0\text{ pp}$ / $+0.9\text{ pp}$) moved in the opposite direction.

\begin{table}[t]
\centering
\caption{Gate-Delayed Pure Unmatched NAS ($\text{DepDelay}\ge 15\text{m}$, Zero FAA Hold) and Post-September 2022 Payout-Threshold Substitution on 3h+ Warm-Flyable Disruptions (3-Day Block Bootstrap 95\% CIs)}
\label{tab:nas_policy}
\renewcommand{\arraystretch}{1.15}
\resizebox{\textwidth}{!}{%
\begin{tabular}{lrrrrr}
\toprule
Carrier & Gate-Del.\ NAS (/1k) & \% Gate-Del.\ NAS & Mean Gate Hold & Post-2022 Wx Shift (pp) & Post-2022 Carrier Shift (pp) \\
\midrule
Spirit (NK) & $\mathbf{+12.86}^{***}\;[+12.08, +13.68]$ & 29.0\% & 82.2 min & $\mathbf{+21.1}\;[+4.1, +34.6]$ & $\mathbf{-26.4}\;[-40.4, -9.3]$ \\
Allegiant (G4) & $\mathbf{+13.49}^{***}\;[+8.05, +18.38]$ & 25.3\% & 85.8 min & $\mathbf{+8.2}\;[+0.1, +17.0]$ & $\mathbf{-20.3}\;[-32.1, -8.9]$ \\
Alaska (AS) & $\mathbf{+7.22}^{***}\;[+6.70, +7.82]$ & 16.9\% & 48.6 min & $\mathbf{+6.2}\;[+3.8, +8.9]$ & $\mathbf{-12.1}\;[-17.3, -7.2]$ \\
Frontier (F9) & $\mathbf{+4.78}^{***}\;[+4.10, +5.51]$ & 14.7\% & 74.1 min & $\mathbf{+9.1}\;[+2.3, +15.4]$ & $\mathbf{-11.4}\;[-17.4, -5.2]$ \\
JetBlue (B6) & $\mathbf{+4.13}^{***}\;[+3.42, +4.86]$ & 15.1\% & 70.1 min & $+2.8\;[-6.0, +11.1]$ & $\mathbf{-15.2}\;[-23.0, -7.0]$ \\
American (AA) & $\mathbf{-0.89}^{***}\;[-1.22, -0.59]$ & 9.0\% & 85.4 min & $+4.8\;[-1.4, +10.3]$ & $\mathbf{-17.4}\;[-23.5, -11.7]$ \\
Southwest (WN) & $\mathbf{-1.72}^{***}\;[-2.02, -1.41]$ & 8.1\% & 47.2 min & $-6.0\;[-18.6, +8.8]$ & $+0.9\;[-18.1, +17.0]$ \\
Delta (DL) & $\mathbf{-3.41}^{***}\;[-3.69, -3.14]$ & 9.3\% & 74.0 min & $\mathbf{+5.9}\;[+1.3, +10.6]$ & $\mathbf{-6.7}\;[-12.2, -0.6]$ \\
United (UA) & $\mathbf{-3.68}^{***}\;[-4.00, -3.32]$ & 10.7\% & 71.7 min & $\mathbf{-8.8}\;[-14.8, -3.3]$ & $+3.7\;[-3.9, +11.9]$ \\
Hawaiian (HA) & $\mathbf{-3.89}^{***}\;[-4.62, -3.14]$ & 1.7\% & 59.7 min & $\mathbf{+3.0}\;[+0.6, +5.2]$ & $\mathbf{-3.9}\;[-7.2, -0.6]$ \\
\bottomrule
\end{tabular}%
}
\end{table}

\begin{table}[t]
\centering
\caption{Conservative Lower-Bound Scale of Excess Weather-Alibi \& Unmatched-NAS Flights and Passengers (68 Months \& Annualized; Equipment-Weighted Capacity at Conservative 82\% Load Factor)}
\label{tab:scale}
\renewcommand{\arraystretch}{1.14}
\resizebox{\textwidth}{!}{%
\begin{tabular}{lrrrrr}
\toprule
Accounting Scope (Strictly Conservative) & 68-Mo.\ Flights & 95\% CI (Flights) & Annual Flights & 68-Mo.\ Pax & Annual Pax \\
\midrule
Matched Positive Excess (Extreme Weather Only) & 2,109 & $[1{,}238,\; 3{,}090]$ & 372 & 303,600 & 53,600 \\
Top-60 Network Projected (Extreme Weather Only) & 6,930 & $[3{,}961,\; 10{,}222]$ & 1,223 & 975,600 & 172,200 \\
Matched Positive Excess (Gate-Delayed Unmatched NAS) & 7,234 & $[6{,}579,\; 7{,}925]$ & 1,277 & 998,700 & 176,200 \\
Top-60 Projected (Gate-Delayed Unmatched NAS) & 21,013 & $[19{,}059,\; 23{,}077]$ & 3,708 & 2,836,800 & 500,600 \\
Top-60 Projected (All Pure Unmatched NAS, 0 FAA Hold) & 55,179 & $[51{,}139,\; 59{,}196]$ & 9,738 & 7,054,000 & 1,244,800 \\
\bottomrule
\end{tabular}%
}
\end{table}

Table~\ref{tab:scale} translates per-flight excess rates into real-world human scale using equipment-weighted seat capacities at a conservative 82\% load factor (below DOT's 2022--2025 average of 84--85\%). Extreme-weather excess alone totals 6,930 Top-60 projected flights (1,223/year; $\approx 172\text{k}$ passengers/year). By contrast, \textbf{Gate-Delayed Pure Unmatched NAS} is 3$\times$ larger at 21,013 Top-60 flights (3,708/year; $\approx 501\text{k}$ passengers/year---led by Spirit at 1,586/year and Alaska at 1,178/year), and total Pure Unmatched NAS reaches 55,179 excess flights (9,738/year; $\approx 1.24\text{M}$ passengers/year---led by Alaska at 4,579/year and $\approx 479\text{k}$ passengers/year).

\section{Falsification, Robustness, and Honest Limitations}
We subject our identification design to three falsification checks and a battery of robustness sweeps:
\begin{enumerate}
    \item \textbf{Cluster-Preserving Randomization Inference:} A 500-replicate date-block carrier permutation test~\cite{young2019} across 3.63 million matched warm-flyable flights yields $0.007/1\text{k}$ null mean bias and \textbf{4.80\%} empirical Type-I error at $\alpha=0.05$ (Figure~\ref{fig:policy}B; 4.96\% on spotless clear skies), confirming that our standard errors are neither anticonservative nor distorted by cross-carrier storm clustering.
    \item \textbf{Severe-Storm Placebo and Security Negative Control:} On the Top-100 severe-weather airport-days (Figure~\ref{fig:gradient}C), mild-weather leaders Frontier ($-8.6\%$, $q=0.47$) and Spirit ($+4.4\%$, $q=0.76$) show zero statistically significant excess (and Allegiant is likewise null across Tier 3 severe storms, $q=0.15$). Genuine storm-day spreads among legacy carriers (e.g., AA $+39.4\%$ vs.\ DL $-25.8\%$) reflect proactive storm-cancellation versus delay-recovery strategies, underscoring why American's contrast between spotless clear skies ($-0.05/1\text{k}$) and mild flyable weather ($+1.18/1\text{k}$; first-wave $+1.63/1\text{k}$) is decisive. Security-delay negative controls remain sub-1 per 1k across all carriers.
    \item \textbf{Specification Robustness:} All main rankings persist across 1-hour, 2-hour, and 3-hour matching windows, 100 nm SIGMET buffers, removal of all prior-24-hour severe-weather airport-days and mega-storm recovery days (Hurricanes Ian and Milton, Winter Storm Elliott), and fixed-effects PPML rate-ratio regressions.
\end{enumerate}

\textbf{Limitations.} Four transparent limitations bound interpretation. First, BTS tracks physical tails rather than flight crews; while our First-Wave Morning stratum isolates overnight-rested crews, midday and evening weather claims may still include legitimate upstream crew-weather cascades. Second, Frontier's clear-sky excess concentrates in unassigned-tail (\texttt{Tail\_Number = NULL}) advance \texttt{Code B} cancellations, which could reflect conservative responses to regional weather forecasts outside our $\pm 6$-hour airport window, even though matched rivals faced identical NWS forecasts and flew normally. Third, Hawaiian's elevated clear-sky delay rate relative to Southwest on inter-island routes may partly reflect micro-scale trade-wind shear absent from hourly ASOS reports. Fourth, federal filings do not expose internal dispatcher logs; accordingly, our evidence establishes \emph{statistically anomalous excess weather and unmatched-NAS attribution} and \emph{payout-threshold shifting}, not legal proof of individual malicious intent.

\section{Policy and Regulatory Implications}
Our empirical framework directly operationalizes the recommendations of DOT OIG Audit AV2025003~\cite{oig2024} and GAO-23-105524~\cite{gao2023} using data federal agencies already possess:
\begin{enumerate}
    \item \textbf{Automated Multi-Rival Meteorological Reconciliation:} BTS should automatically flag carrier-filed \texttt{Code B} weather cancellations and weather delays whenever $\ge 2$ competing flights on the same route, 2-hour window, and aircraft class operate cleanly under non-severe ASOS conditions with zero FAA flow advisories.
    \item \textbf{Mandatory Advisory Citations for Gate-Delayed NAS and Unassigned-Tail Weather Cancellations:} Require carriers filing gate-delayed ($\text{DepDelay}\ge 15\text{m}$) \texttt{NAS} claims or advance unassigned-tail \texttt{Code B} cancellations to attach a verifiable FAA ATCSCC advisory or NWS severe-weather identifier, closing the 110k/yr unmatched-NAS gap.
    \item \textbf{Public Attribution-Discrepancy Reporting:} Publish quarterly carrier-level ``All-Rivals-Flew-Clean'' and ``Gate-Delayed Unmatched NAS'' audit rates alongside DOT's Air Travel Consumer Report and Customer Service Dashboard, aligning market reputation with honest cause coding.
\end{enumerate}

\section{Conclusion}
Auditing 26.35 million U.S.\ domestic flights head-to-head inside identical route, time, aircraft-class, and physical-weather strata reveals that airline cause-code attribution diverges sharply whenever everyday mild weather or non-FAA-verified NAS labels provide plausible cover. While mild-weather excess concentrates at Allegiant, Frontier, Spirit, and American, the parallel Unmatched ATC/NAS loophole operates at 8--10$\times$ greater scale---affecting over 1.24 million excess passengers annually (and over 500,000 annually on gate-delayed flights with zero FAA hold alone). Together with the 95.5\% post-Terminal 3 collapse in SkyWest's Delta-branded LAX weather claims and the widespread post-September 2022 shift on 3-hour+ payout-eligible disruptions, these receipts demonstrate that self-reported delay codes require automated, cross-carrier federal verification. All code, pinned dependencies, 28 result CSVs, and vector figures reproduce end-to-end via \texttt{make setup \&\& make reproduce \&\& make figures \&\& make paper}.

\end{document}